# Symmetry-driven Multipiezo Effect with Five Coexisting Responses in Janus $Cr_2XYO$ Altermagnets

Kai Cheng,[1] Liuzhen He,[1] Sandong Guo,[1,*] Yan Su,[2] Xue Jiang,[3,4] and Jijun Zhao[3,4,*]

*[1]School of Electronic Engineering, Xi’an University of Posts and Telecommunications, Xi’an 710121, China*

*[2]Key Laboratory of Materials Modification by Laser, Ion and Electron Beams (Dalian University of Technology), Ministry of Education, Dalian 116024, China*

*[3]Guangdong Basic Research Center of Excellence for Structure and Fundamental Interactions of Matter, Guangdong Provincial Key Laboratory of Quantum Engineering and Quantum Materials, School of Physics, South China Normal University, Guangzhou 510006, China*

*[4]Quantum Science Center of Guangdong-Hong Kong-Macao Greater Bay Area, Shenzhen-Hong Kong International Science and Technology Park, Shenzhen 518000, China*

**Correspondence and requests for materials should be addressed to Sandong Guo (sandongyuwang@163.com)or Jijun Zhao (zhaojj@scnu.edu.cn)*

## ***Abstract***

First-principles calculations show that Janus $Cr_2XYO$ (X/Y = S, Se, Te) monolayers, which are thermally, dynamically, and mechanically stable and retain the Néel antiferromagnetic order together with the nonrelativistic spin splitting, combine five responses, namely piezovalley, piezomagnetism, piezoelectricity, piezomagneto-optics, and piezo-Hall, all governed by a single uniaxial strain. The $C_4zT$ symmetry of the $P4'm'm$ magnetic space group keeps the X and Y valleys degenerate, and the uniaxial strain removes this symmetry and produces a valley polarization of up to 272 meV in $Cr_2STeO$. With hole doping, the same strain saturates the net magnetization at 0.02 μB per unit cell in $Cr_2SeTeO$, the saturation efficiency being governed by the valence-band spin splitting (767 meV) rather than by the valley polarization alone. Janus formation breaks the out-of-plane mirror and spatial-inversion symmetries, yielding an intrinsic out-of-plane polarization with $e_{31}$ = 90.26 pC/m and $d_{31}$ = 0.81 pm/V in $Cr_2STeO$. Most importantly, the diagonal mirror $\sigma_d$ and $C_4zT$ forbid both the magneto-optical and anomalous Hall channels at zero strain; uniaxial strain lowers the magnetic group to $Pm'm'2$ and opens both channels, with polar Kerr rotations of 44.9~63.6 mdeg and anomalous Hall conductivities of 151~302 S $cm^{-1}$. Because all five responses originate from the same symmetry breaking, they are programmable along a single strain path.

**Keywords:** Altermagnetism; Multipiezo effect; Magneto-optical Kerr effect; Anomalous Hall conductivity; First-principles calculations

# 1. Introduction

Functionalism two-dimensional materials has long been constrained by the fact that a given material excels at a single response[1]: piezoelectrics are mostly insulators, ferromagnets suffer from stray fields, and valleytronics requires separate electrical addressing[2]. Because the responses are fragmented, a device must provide a separate excitation and read-out line for every function; if a single external field could drive several responses at once, functional integration would reduce to the control of one variable. Strain is precisely such a universal knob: it leaves the chemical composition unchanged yet modifies the lattice symmetry, the orbital overlap and the valley energies at the same time, and in two dimensions it can be applied continuously through a substrate or a flexible support. The phenomenon in which one mechanical deformation drives several responses, such as piezovalley, piezomagnetism, and piezoelectricity, is termed the multipiezo effect[3,4].

A multipiezo effect requires a material that simultaneously hosts several degrees of freedom, such as spin, valley, and polarity, which are also sensitive to the same strain. Altermagnets provide such a platform[5,6,7]: the real-space spins are fully compensated while the momentum space retains an alternating spin splitting, so that spin and momentum are strongly coupled. The alternating spin splitting has been directly resolved by angle-resolved photoemission spectroscopy (ARPES) in MnTe and CrSb[8,9]. Janus formation then introduces an out-of-plane polarity[10] and makes electromechanical coupling possible. The $M_2X_2O$ family, with its simple structure, tunable gap and directly applicable in-plane strain, is an ideal host[11]. The pristine $Cr_2X_2O$ ($P4/mmm$)[12] retains inversion $P$ and the horizontal mirror $\sigma_h$, and Janus formation by replacing the top and bottom chalcogens by different elements lowers the symmetry to $P4mm$, breaks both $\sigma_h$ and inversion $P$, and brings out the out-of-plane polarity and the piezoelectric response.

The strength of a multipiezo effect is not set by the strain magnitude alone but, first of all, by symmetry, which decides which channels are allowed. The magneto-optical Kerr effect (MOKE) is contributed only by the antisymmetric part of the optical conductivity tensor, and whether that part exists depends entirely on the magnetic point group: among the 122 magnetic point groups only the 31 that contain an antisymmetric component[13] allow a Kerr effect, whereas for the others $\sigma_{ij}$ remains a symmetric tensor and the Kerr angle vanishes identically. The anomalous Hall conductivity (AHC) is in turn given by the Brillouin-zone integral of the occupied Berry curvature[14,15], and it vanishes identically whenever the system retains a symmetry operation[16] that pairs the Berry curvature with opposite sign.

The criterion is supported by experiment where a spontaneous anomalous Hall effect (AHE) has been measured in $RuO_2$[17]. This is why the AHE is strictly forbidden in *PT*-type antiferromagnets such as CuMnAs[18,19], whereas type-IV magnets exhibit an AHE because mirror reflection allows $\sigma_{xy}$[20]. Two-dimensional multipiezo effects have been reported in recent years, with $V_2SeTeO$ being the first system[3] to combine piezoelectricity, piezovalley and piezomagnetism. However, these studies mostly stop at these three responses[4,21,22], and piezomagneto-optics and piezo-Hall, namely strain-induced MOKE and AHE, have rarely been brought into the same framework.

Here we take three Janus monolayers, $Cr_2SSeO$, $Cr_2STeO$ and $Cr_2SeTeO$, as examples and use first-principles calculations to examine their structural stability and multipiezo effect along a unified uniaxial strain path, including piezovalley, piezomagnetism, piezoelectricity, piezomagneto-optics and piezo-Hall five responses. All three are stable *P4mm* tetragonal semiconductors: no imaginary phonon frequencies, intact structures in ab initio molecular dynamics, and elastic constants satisfying the Born–Huang criteria[23]; the magnetic ground state is Néel antiferromagnetic (AFM) with an out-of-plane easy axis, a zero net moment and pronounced spin splitting. We note that Cr2SeTeO show higher magnetocrystalline anisotropy energy (MAE) than that of most reported two-dimensional antiferromagnets. Uniaxial strain lifts the *C4zT*-protected valley degeneracy and produces a valley polarization that grows with strain; hole doping converts the valley polarization into a saturable net magnetization whose efficiency is set jointly by the spin splitting at the valence-band top and the valley energy competition. The Janus asymmetry also yields an intrinsic out-of-plane piezoelectric response. Most importantly, the piezomagneto-optics and piezo-Hall channels, strictly forbidden at zero strain by diagonal mirror $\sigma_d$, open simultaneously under strain: the Kerr angle reaches 45 ~ 64 mdeg and the AHC rises to the order of hundreds S/cm, providing two independent read-out paths for the same magnetic order. The five channels are activated by one and the same symmetry breaking, making Janus $Cr_2XYO$ a strain-programmable multipiezo platform.

## 2. Computational methods

First-principles calculations were performed within the framework of density functional theory (DFT) using the Vienna Ab initio Simulation Package (VASP)[24] with spin polarization switched on throughout. The interaction between the ionic cores and the valence electrons was described by the projector augmented-wave[25,26] (PAW) method, and the exchange–correlation functional was treated at the level of the generalized gradient approximation (GGA) in the Perdew–Burke–Ernzerhof (PBE) form[27]. A plane-wave cutoff energy of 600 eV was employed. For the Cr 3*d* states, the on-site Coulomb repulsion was treated with the Dudarev approach[28,29], with an effective Hubbard parameter $U_{\mathrm{eff}} = 3.5$ eV. The convergence criteria for the total energy and for the residual forces were set to 10−8 eV and 0.001 eV/Å, respectively. The Brillouin zone was sampled with a $12 \times 12 \times 1$ Monkhorst–Pack[30] grid. A vacuum layer 20 Å thick was introduced along the $z$ direction to avoid spurious interactions between periodic images. Spin–orbit coupling (SOC) was included self-consistently in the calculations of the MAE, the MOKE, and the AHC. The lattice dynamics were studied by density functional perturbation theory[31] (DFPT): for the stable magnetic ground state, the phonon properties were calculated with a $2 \times 2 \times 1$ supercell and a $3 \times 3 \times 1$ $k$-point grid, and the results were post-processed with the Phonopy package[32] to obtain the phonon dispersion relations. The thermal stability was examined by ab initio molecular dynamics (AIMD) simulations. Starting from a fully relaxed $4 \times 4 \times 1$ supercell, canonical (NVT) simulations were carried out at 300 K with a Nosé–Hoover[33] thermostat, a time step of 1 fs and a $1 \times 1 \times 1$ Γ-centred $k$-point grid; 5000 ionic steps were run, corresponding to a total simulation time of 5 ps, and the most stable magnetic ground state was maintained.

The MOKE and AHC were evaluated from maximally localized Wannier functions (MLWFs) constructed with the Wannier90 code[34]. Starting from the first-principles wave functions and band information, the Cr $d$, O $p$ and X/Y chalcogen $p$ orbitals were used as initial projections to build a tight-binding Hamiltonian containing 38 Wannier functions. The Wannierization was performed on a uniform $12 \times 12 \times 1$ $k$-point grid, and the accuracy of the Wannier model was verified by comparing the Wannier-interpolated bands with the first-principles bands (Fig. S1). For MOKE, the frequency-dependent complex optical conductivity tensor $\sigma_{\alpha\beta}(\hbar\omega)$ was calculated from the Wannier-interpolated Hamiltonian with the Kubo formula[35,36] on a $125 \times 125 \times 1$ $k$-point grid, using an energy broadening of 0.1 eV. On this basis, and by imposing the optical boundary conditions for a two-dimensional layer on a non-magnetic substrate with refractive index $n = 1.46$, the polar Kerr rotation angle $\theta_{\mathrm{K}}$ was obtained as a function of photon energy. For the AHC, the Berry curvature of each occupied band was first computed with the Kubo formula[15,35] and then integrated over the occupied states throughout the Brillouin zone. The initial integration used a uniform $25 \times 25 \times 1$ $k$-point grid; because the Berry curvature varies steeply in parts of the Brillouin zone, a $5 \times 5$ local refinement was further applied[15] to improve the accuracy and convergence of the integration. By shifting the chemical potential, the occupied $k$ points and the band occupations were scanned to obtain the dependence of the in-plane AHC $\sigma_{xy}$ on the Fermi level over ±2 eV around the intrinsic Fermi level, with an energy step of 0.05 eV. The relevant formulas and computational details are given in later discussion.

# 3 Results and discussion

## 3.1 Crystal, magnetic, and electronic structure of Janus $Cr_2XYO$ monolayers

Figures 1(a) and 1(b) show the top and side views of the optimized monolayer structures of $Cr_2XYO$ (X/Y = S, Se, Te, X ≠ Y). The Cr and O atoms alternate in the plane and form the central framework, while the two different chalcogen atoms X and Y are located on the two sides of this layer, giving the characteristic Janus structure[37]. All three systems crystallize in the tetragonal *P4mm* space group (point group *C4v*), with optimized lattice constants of 4.06 Å for $Cr_2SSeO$, 4.10 Å for $Cr_2STeO$ and 4.11 Å for $Cr_2SeTeO$, respectively. This configuration preserves the in-plane fourfold rotational symmetry $C_{4z}$ while intrinsically breaking the spatial inversion symmetry along the out-of-plane direction, which provides the structural basis for the physical responses discussed below. The structural stability of $Cr_2XYO$ was examined from the thermal, dynamical and mechanical points of view. Figure 1(c) shows the AIMD simulation of $Cr_2SSeO$ in the NVT ensemble at 300 K for 5 ps with a time step of 1 fs; the material remains structurally intact throughout the simulation, with no structural collapse and a stable total energy. The AIMD results for $Cr_2STeO$ and $Cr_2SeTeO$ (Fig. S2(a)–(b)) exhibit the same behaviour, confirming the good thermal stability of the studied systems. Figure 1(d) presents the calculated phonon dispersion of $Cr_2SSeO$, which shows no imaginary frequency along the high-symmetry paths of the Brillouin zone; the phonon spectra of $Cr_2STeO$ and $Cr_2SeTeO$ (Fig. S2(c)–(d)) are likewise free of imaginary modes, indicating dynamical stability. The elastic constant matrices of the three monolayers were further calculated by DFPT (Table 1); applying the Born–Huang mechanical stability criteria for the *P4mm* space group ($C_{11} > 0$, C66 > 0, $C_{11} > |C_{12}|$) shows that all three materials satisfy the requirements for mechanical stability. The above results demonstrate that these materials are thermally, dynamically and mechanically stable.

To determine the magnetic ground state of $Cr_2XYO$, the ferromagnetic (FM) configuration and three possible AFM configurations, including Néel AFM, stripy AFM and zigzag AFM, were constructed (Fig. S3) and their total energies were compared in 2×2×1 supercells. The lowest-energy configuration of $Cr_2SSeO$, $Cr_2STeO$ and $Cr_2SeTeO$ is the Néel AFM order, in which the two Cr atoms in the primitive cell carry antiparallel moments and each Cr has four in-plane Cr nearest neighbours of opposite spin, forming a Néel pattern; for each system the FM, stripy AFM and zigzag AFM configurations lie distinctly higher in energy, with FM–ground-state energy differences of 490~864 meV and stripy AFM and zigzag AFM difference concentrated in the range 250~400 meV. The supercell total energies of all configurations are listed in Table S1[38]. The MAE, defined as the difference in total energy between in-plane and out-of-plane magnetization directions, is an important quantity characterizing the easy-axis orientation and the thermal stability of the magnetic state. For the parent $Cr_2X_2O$ systems, the MAE always favours an out-of-plane easy axis and increases with the atomic number of the chalcogen: 0.22 meV/f.u. for $Cr_2S_2O$, 0.59 meV/f.u. for $Cr_2Se_2O$ and 3.32 meV/f.u. for $Cr_2Te_2O$, a trend originating from the stronger spin–orbit coupling of the heavier atoms. After the Janus mixed-chalcogen structures are formed, all three systems retain the same out-of-plane easy axis as the parent compounds, with MAEs of 0.38, 0.77 and 1.51 meV/f.u. for $Cr_2SSeO$, $Cr_2STeO$ and $Cr_2SeTeO$, respectively; each value lies between those of the two corresponding parent systems. In particular, the MAE of $Cr_2SeTeO$ is not only markedly larger than those of the other two Janus monolayers but also exceeds those of most reported two-dimensional antiferromagnets[1], providing a high anisotropy barrier that favours the preservation of the magnetic state at finite temperature.

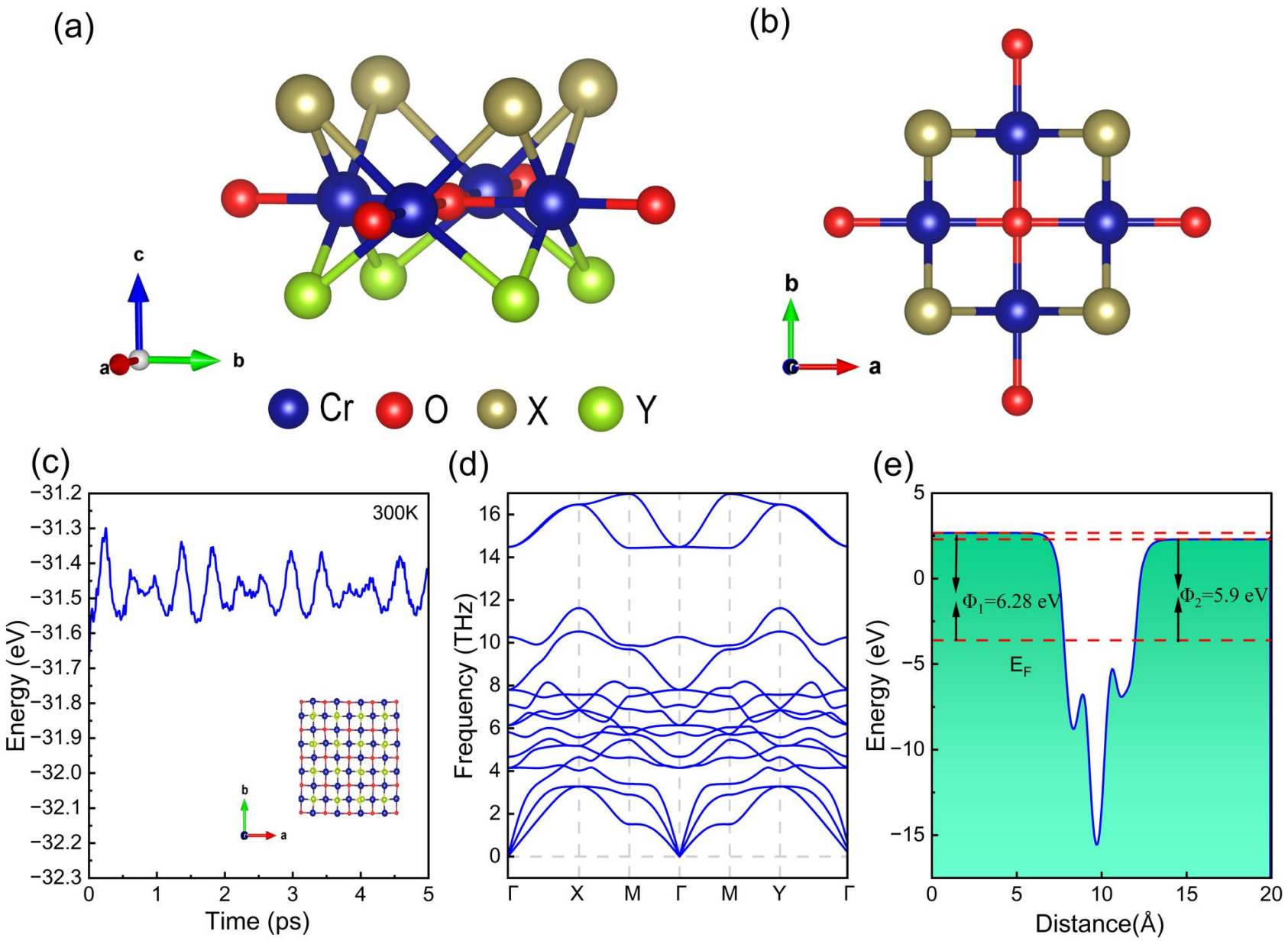

**FIG. 1.** Crystal structure (a) top view and (b) side view of Janus $Cr_2XYO$ (X/Y = S, Se, Te) monolayers, where the blue, red, green and brown spheres represent Cr, O and X and Y chalcogen atoms on the upper and lower sides of the framework, respectively. (c) The total energy of $Cr_2SSeO$ during AIMD at 300 K, the inset showing the final atomic configuration. (d) Phonon dispersion of $Cr_2SSeO$ along the high-symmetry path; (e) Planar-averaged electrostatic potential of $Cr_2SSeO$, the dashed lines marking the Fermi level and the vacuum levels on both sides.

**Table 1.** Lattice constant $a$ (Å), vacuum potential difference $\Delta V$ (eV), magnetocrystalline anisotropy energy MAE (meV/f.u.), spin splitting at the valence-band top $\Delta E_s$ (meV), band gap $E_g$ (eV), in-plane elastic constants $C_{11}$ and $C_{12}$ (N/m), and piezoelectric stress $e_{31}$ (pC/m) and strain $d_{31}$ (pm/V) coefficients of Janus $Cr_2XYO$ monolayers. All three monolayers are indirect-gap semiconductors; $\Delta Es$ is evaluated at the degenerate X/Y valleys for $Cr_2STeO$ and $Cr_2SeTeO$, and at the Γ–X/Γ–Y line valleys for $Cr_2SSeO$.

| | $a$ | $\Delta V$ | MAE | $\Delta E_s$ | $E_g$ | $C_{11}$ | $C_{12}$ | $e_{31}$ | $d_{31}$ |
| --- | --- | --- | --- | --- | --- | --- | --- | --- | --- |
| $Cr_2SSeO$ | 4.06 | 0.38 | 0.38 | 2 | 0.93 | 109.16 | 13.66 | 38.98 | 0.31 |
| $Cr_2STeO$ | 4.10 | 0.88 | 0.77 | 652 | 0.57 | 99.78 | 11.26 | 90.26 | 0.81 |
| $Cr_2SeTeO$ | 4.11 | 0.53 | 1.51 | 767 | 0.51 | 97.92 | 11.72 | 55.12 | 0.50 |

## 3.2 Piezovalley effect

Figure 2 shows the spin-resolved band structures of the $Cr_2XYO$ monolayers along the high-symmetry path Γ–X–M–Y–Γ, where the blue and red solid lines represent spin-up and spin-down states, respectively. For comparison, Fig. S4 shows the band structures of the pristine $Cr_2X_2O$ monolayers, all of which are indirect-gap semiconductors[39] with the conduction-band minimum (CBM) at Γ: for $Cr_2S_2O$ and $Cr_2Se_2O$ the valence-band maximum (VBM) lies at the two degenerate valleys on the Γ–X and Γ–Y lines, whereas for $Cr_2Te2O$ the VBM is located at the degenerate X and Y points (denoted as $Vx$ and $Vy$ later)[40]. The band gap of the parent compounds decreases monotonically with increasing atomic number of the chalcogen: 0.93 eV for $Cr_2S_2O$, 0.92 eV for $Cr_2Se_2O$ and 0.25 eV for $Cr_2Te_2O$. After the Janus $Cr_2XYO$ monolayers are formed, all three systems remain indirect-gap semiconductors, with gaps of 0.93, 0.57 and 0.51 eV for $Cr_2SSeO$, $Cr_2STeO$ and $Cr_2SeTeO$, respectively, again following the trend of decreasing gap with increasing average atomic number of the X and Y sites. The CBM and VBM positions are as follows: the CBM of $Cr_2SSeO$ and $Cr_2SeTeO$ remains at Γ, whereas that of $Cr_2STeO$ shifts and appears simultaneously between X–M and Y–M; the VBM of $Cr_2SSeO$, like that of its parents, lies on the X–Γ and Y–Γ lines, while the VBMs of $Cr_2STeO$ and $Cr_2SeTeO$, like that of the parent $Cr_2Te2O$, are located at the degenerate X/Y points. For convenience, the valley of $Cr_2SSeO$ on the X–Γ line and the valley of $Cr_2STeO$ and $Cr_2SeTeO$ at X are both denoted $Vx$, and the valley of $Cr_2SSeO$ on the Y–Γ line and the valleys of $Cr_2STeO$ and $Cr_2SeTeO$ at Y are denoted $Vy$.

The magnetic space group of the Janus $Cr_2XYO$ monolayers is $P4'm'm$. The combined operation of time reversal $T$ and the fourfold rotation $C_{4z}$, denoted $C_{4z}T$, maps the wave vector $(k_x, k_y)$ to $(-k_y, k_x)$ and thus transforms $Vx$ into $Vy$ while reversing the out-of-plane spin component. Consequently, $C_{4z}T$ symmetry requires $E_{\uparrow}(Vx) = E_{\downarrow}(Vy)$, i.e. the two valleys are degenerate in energy and carry opposite spins. This band degeneracy is the central symmetry constraint of unstrained systems and is the starting point for the strain-induced lifting of the valley degeneracy discussed below. Although the magnetic moments are fully compensated, the bands still exhibit pronounced nonrelativistic spin splitting, the hallmark of altermagnetism (AM). Extracting the spin splitting at the VBM, we obtain 2 meV for $Cr_2SSeO$, 652 meV for $Cr_2STeO$ and 767 meV for $Cr_2SeTeO$, the latter two significantly larger than the former.

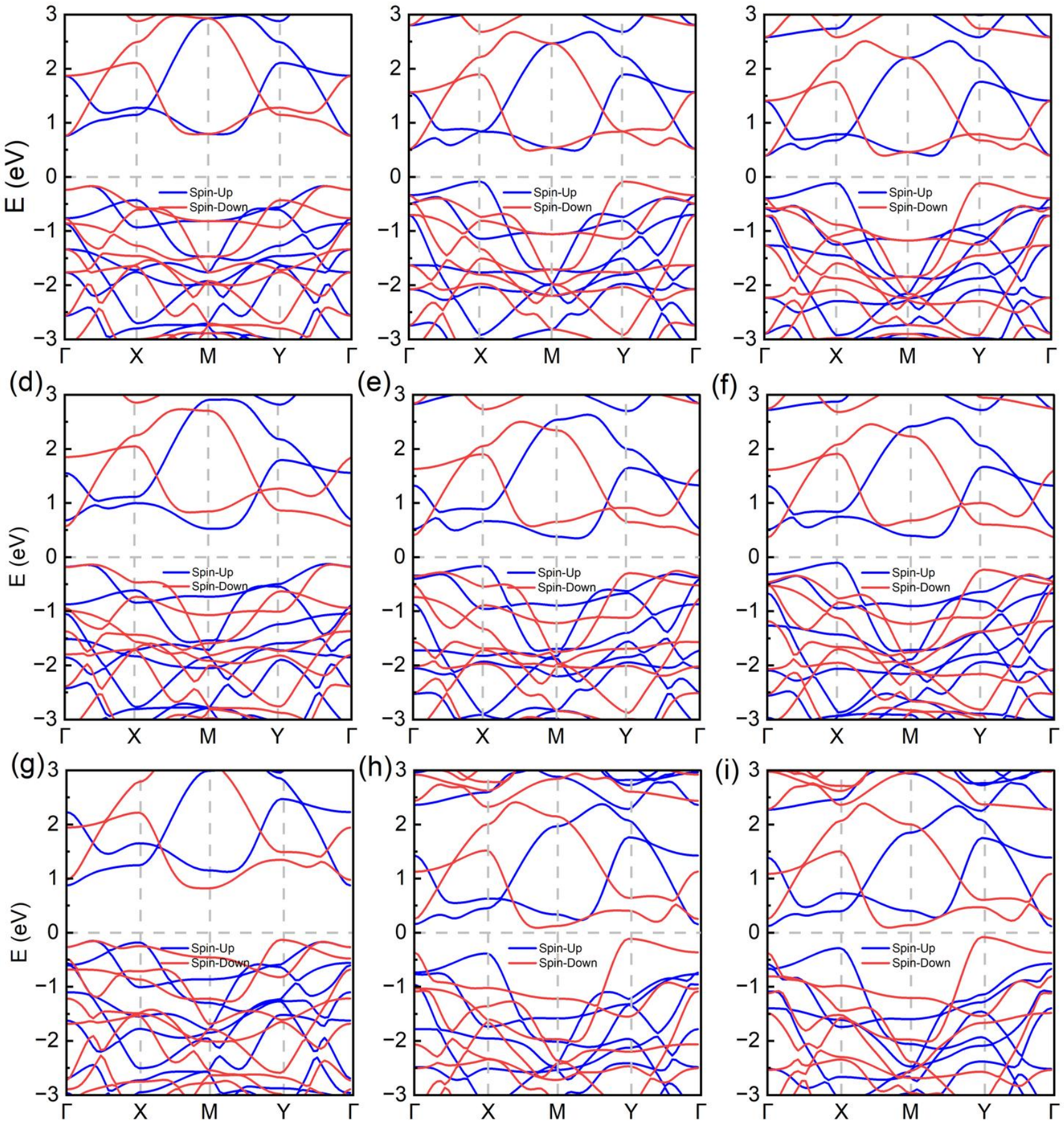

**FIG. 2.** Spin-resolved band structures of the three Janus $Cr_2XYO$ monolayers under different uniaxial strains. (a)–(c) Cr2SSeO, Cr2STeO and Cr2SeTeO without strain; (d)–(f) the same systems under +4% tensile strain; (g)–(i) under −4% compressive strain. Blue and red curves represent spin-up and spin-down states, respectively, and the Fermi level is set to zero.

In the unstrained state, $C_{4z}T$ symmetry keeps the valleys of all three Janus monolayers degenerate, so that no valley polarization appears. Applying uniaxial strain is a practical and highly tunable means of inducing valley polarization: strain disturbs the in-plane lattice and breaks the original fourfold symmetry, so that the formerly equivalent crystallographic directions are no longer equivalent and the constraint enforcing valley degeneracy is removed. In this work, uniaxial strain is applied along the $a$ axis to examine the feasibility of strain-induced valley polarization. Figure 2(d)–(i) show the band structures under +4% (tensile) and −4% (compressive) strain. Under +4% tensile strain, the Vx valley of $Cr_2STeO$ and $Cr_2SeTeO$ lies clearly above $Vy$; under −4% compressive strain the order is reversed, $Vy$ lying above $Vx$. For $Cr_2SSeO$, $Vx$ lies above $Vy$ under +4% tensile strain, whereas under −4% compressive strain $Vx$ and $Vy$ migrate in momentum space (to the X and Y points, respectively) and $Vy$ lies above $Vx$. To quantify the piezovalley effect, the valley polarization is defined as $\Delta E = E(Vy) - E(Vx)$. The strain evolution of the valence-band valley polarization of the three Janus materials is shown in Fig. 3(a). The valley polarizations of $Cr_2STeO$ and $Cr_2SeTeO$ increase monotonically with strain: −130 and −127 meV at +4% tensile strain, rising to 272 and 202 meV at −4% compressive strain. The piezovalley response is clearly larger than that of the $V_2SeTeO$ monolayer[41] (130–150 meV) and is of the same order of magnitude as that of $Nb_2Se_2O$[42] (about 264 meV). $Cr_2SSeO$ exhibits a distinctive two-stage feature of slow and then rapid growth: in the slow region from −3% to +4%, the valley polarization increases slowly with strain, reaching only about 10.4 meV under +4% tensile strain and only −12.2 meV under −3% compressive strain; in the rapid region at −4% and deeper compression, the valley polarization increases sharply with strain, reaching 46 meV, 64 meV and 86 meV at −4%, −5% and −6%, respectively. To analyse the origin of the difference in the piezovalley response among the Janus monolayers, we compared the band distributions near the Fermi level of $Cr_2SSeO$ and $Cr_2SeTeO$, as shown in Figs. 3(d) and 3(e). At 0% and −4% strain, the bands of $Cr_2SeTeO$ near the Fermi level are relatively simple, with the valence-band valleys always remaining at the high-symmetry X and Y points, where the valley-strain response is markedly stronger than that at the lower-symmetry K points along X–Γ/Y–Γ, yielding a strong piezovalley response. For $Cr_2SSeO$, by contrast, the band distribution near the Fermi level is more complex, with competition between the X–Γ/Y–Γ valleys and the X/Y valleys: at 0% strain the valleys on the X–Γ/Y–Γ lines prevail and lie 260 meV above the X/Y valleys, so that the piezovalley response is weak, whereas at −4% strain the X/Y valleys begin to dominate and the piezovalley response becomes markedly enhanced, similar to the case of $Cr_2SeTeO$.

## 3.3 Piezomagnetic effect

The piezomagnetic effect originates from the cooperative control of the valley degree of freedom by strain and carrier doping[12,41]. On the basis of the piezovalley effect described above, to examine how carrier doping tunes the piezomagnetic effect of Janus $Cr_2XYO$, we investigated the influence of uniaxial strain and hole doping (including concentrations $n$ of 0.000, 0.004, 0.012 and 0.02 h/u.c.) on the net magnetization $M$ of Janus $Cr_2XYO$. Figure 3(b) shows the evolution of the net magnetization of the $Cr_2SeTeO$ monolayer under −4% to +4% uniaxial strain and 0 ~ 0.02 h/u.c. hole doping. Without strain the net magnetization is zero at any doping, because the $C_{4z}T$ symmetry keeps the X and Y valleys degenerate in energy; although the two valleys carry opposite spins, the holes are distributed equally between them. Compressive strain gives a positive net magnetization and tensile strain a negative one: once the uniaxial strain has lifted the valley degeneracy, the introduced hole doping lowers the Fermi level, and the holes preferentially occupy the higher-energy valley, so that the occupations of the two spin channels are no longer equal, the system exhibits a net magnetization, and its direction is determined by the sign of the valley polarization $\Delta E$. At different carrier doping concentrations, the net magnetization increases with strain and reaches saturation at a particular strain, at which all the doped carriers are concentrated in a single valley and fully polarized; the saturation value of the net magnetization depends on the carrier doping concentration; for example, for $Cr_2SeTeO$ at a doping concentration of 0.02 h/u.c. the net magnetic moment finally saturates at 0.02 μB. In addition, we note that the rate at which saturation is reached is also affected by the carrier doping concentration, i.e. a larger strain is required to reach saturation at a higher carrier doping concentration. The behaviour of $Cr_2STeO$ is similar to that of $Cr_2SeTeO$, as shown in Fig. S5(b).

The magnetization behaviour of $Cr_2SSeO$ differs markedly from that of the two systems above (Fig. S5(a)): its net magnetization responds much more weakly to strain (−4% to +6%), and saturation is reached more slowly at different carrier doping concentrations, requiring a larger strain. The reason again lies in the band distributions of $Cr_2SSeO$ and $Cr_2SeTeO$ near the Fermi level. The valleys of $Cr_2SeTeO$ always remain at the high-symmetry X and Y points under different strains and maintain a large spin splitting, as shown in Fig. 3(e); it exhibits spin–valley locking[42,43] and can be fully polarized at very small strain. The valence band of $Cr_2SSeO$, as discussed above, involves competition among four valleys, and their contributions to the net magnetization partly cancel each other: when the Fermi level intersects several valleys simultaneously, their contributions cancel that of the main channel. Moreover, the magnetization efficiency is determined by the degree of spin splitting of the valleys. The valleys at the X–Γ/Y–Γ points have a spin splitting much smaller than that of the spin–valley-locking systems (Fig. 3(d)), which further weakens their contribution to the net magnetization. Here the polarization degree $|M|/n$ is used to measure the magnetization efficiency, and 100% means that each hole contributes 1 μB.

When the spin splitting is small, the holes are distributed almost uniformly between the two spin channels of the same valley, so the net magnetization grows very slowly: for example, at $n = 0.01$ h/u.c. the magnetization is only about 34% at −3% and about 47% at +3%. Further evidence can be obtained by comparing the net magnetization under compressive and tensile strain (Fig. S5(a)): the net magnetization under compressive strain is lower than that under tensile strain, and the maximum spin splitting on the compressive side (~10 meV) is smaller than that on the tensile side (28 meV). When compressed below −4%, after the valleys switch to the high-symmetry X and Y points, the situation becomes similar to that of the spin–valley-locking systems: the spin splitting at these points reaches 460~650 meV, comparable to the values of $Cr_2STeO$ and $Cr_2SeTeO$ at the X/Y points; the occupations of the two channels then rapidly become unbalanced, and the net magnetization rises steeply. At −5% strain the polarization degree already reaches 94%, and at −6% it is fully saturated at 0.01 μB/u.c., i.e. each hole contributes 1 μB.

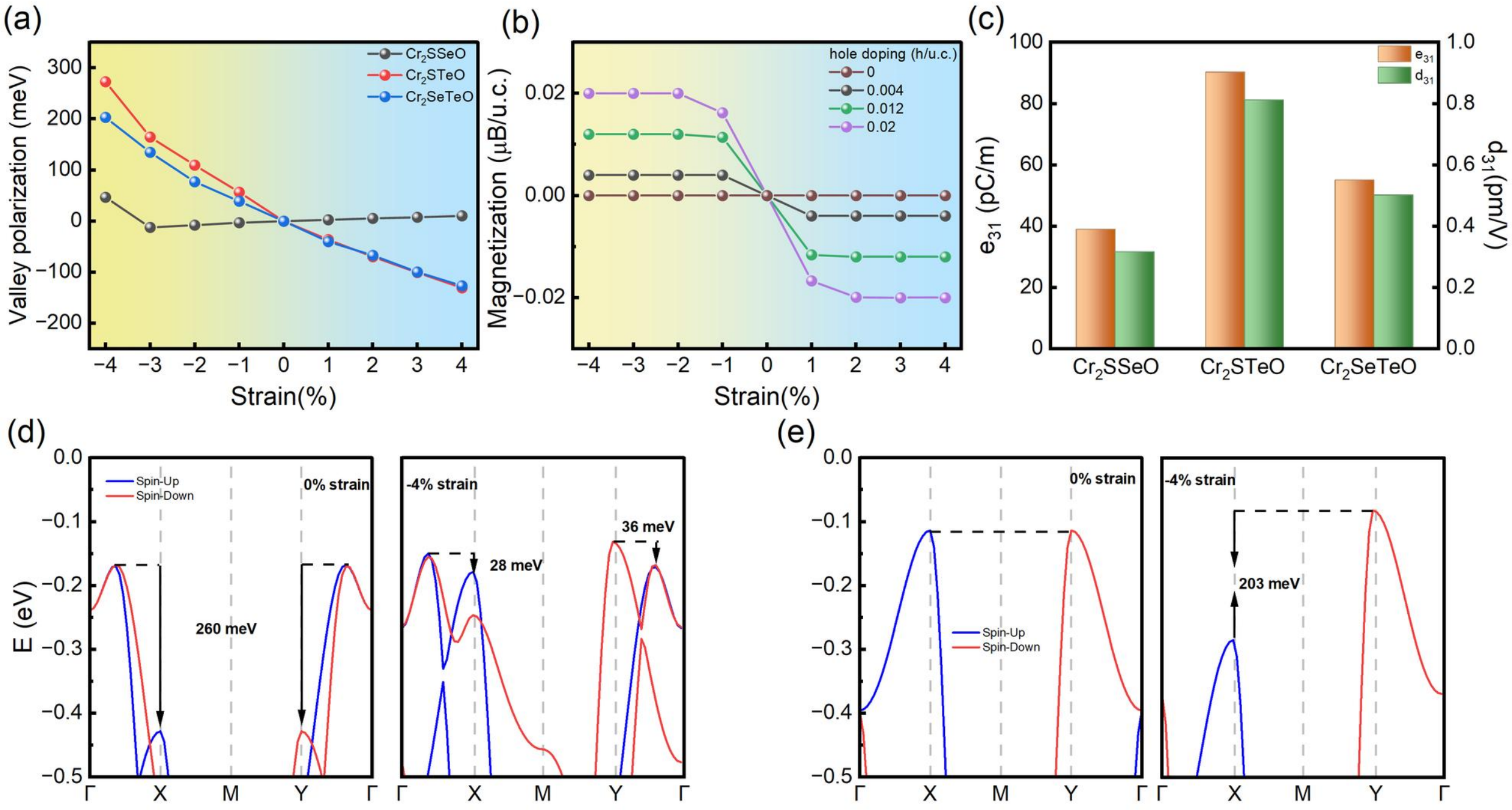

**FIG. 3.** (a) Evolution of the valence-band valley polarization of the three Janus systems with uniaxial strain; (b) Evolution of the net magnetization of $Cr_2SeTeO$ with uniaxial strain at different hole-doping concentrations; (c) Comparison of the intrinsic piezoelectric coefficients of the three Janus systems; Variation of the valence bands near the Fermi-level energy of (d) $Cr_2SSeO$ and (e) $Cr_2SeTeO$ without strain and with –4% uniaxial strain.

## 3.4 Intrinsic piezoelectric effect

The piezoelectric effect refers to the physical phenomenon in which mechanical deformation induces a spontaneous electric polarization[44,45], and requires the crystal to lack a centre of symmetry. The upper and lower surfaces of $Cr_2XYO$ are terminated by two different chalcogen atoms, which breaks both the out-of-plane mirror symmetry and the spatial inversion symmetry, so that an out-of-plane piezoelectric response is intrinsic to the system. To further verify the existence of an intrinsic out-of-plane dipole, we calculated the plane-averaged electrostatic potential of the three Janus monolayers along the out-of-plane direction, as shown in Fig. 1(e) and Fig. S2(e)–(f). The calculated vacuum potential differences between the two surfaces are 0.38 eV for $Cr_2SSeO$, 0.88 eV for $Cr_2STeO$ and 0.53 eV for $Cr_2SeTeO$; this vacuum potential difference corresponds to the difference in work functions between the two sides, indicating that an intrinsic dipole and charge redistribution exist on the two sides of the Janus structure, which provides the structural basis for the out-of-plane piezoelectric response. The piezoelectric coefficients are described by third-rank tensors:

$$e_{ijk} = \frac{\partial P_i}{\partial \sigma_{jk}} = e_{ijk}^{elc} + e_{ijk}^{ion} \tag{1}$$

$$d_{ijk} = \frac{\partial P_i}{\partial \sigma_{jk}} = d_{ijk}^{elc} + d_{ijk}^{ion} \tag{2}$$

where $e_{ijk}$ is the piezoelectric stress tensor, $d_{ijk}$ the piezoelectric strain tensor, $P_i$ the polarization vector, and $\varepsilon_{jk}$ and $\sigma_{jk}$ the strain and stress tensors, respectively; the superscripts “*elc*” and “*ion*” denote the purely electronic and ionic contributions. In first-principles calculations the quantity directly accessible is the piezoelectric stress tensor $e_{ijk}$, and the two tensors are related through the elastic constants $C_{mnjk}$：

$$e_{ijk} = d_{imn} C_{mnjk} \tag{3}$$

In Voigt notation, $d_{ijk}$ and $e_{ijk}$ can be reduced to $d_{i\alpha}$ and $e_{i\alpha}$ , and this reduced notation is adopted throughout the following discussion. Constrained by the tetragonal symmetry[46], the number of independent components of the piezoelectric tensor is greatly reduced; here we focus on the out-of-plane polarization response induced by in-plane strain, which corresponds to the $e_{31}$ and $d_{31}$ components. The calculated results are shown in Fig. 3(b): the piezoelectric stress coefficients $e_{31}$ of $Cr_2SSeO$, $Cr_2STeO$ and $Cr_2SeTeO$ are 38.98, 90.26 and 55.12 pC/m, respectively, and the corresponding piezoelectric strain coefficients $d_{31}$ are 0.31, 0.81 and 0.50 pm/V. These values are higher than those of $CrSSiN_2$ (0.28 pm/V), $MoSiN_3H$ (0.058 pm/V) and Janus MoSSe (0.02 pm/V) as well as other two-dimensional systems[47,48,49], indicating that this family possesses a sizeable out-of-plane piezoelectric response.

## 3.5 Magneto-optical Kerr effect

The MOKE originates from the breaking of time-reversal symmetry, and its occurrence is closely related to a non-zero off-diagonal optical conductivity $\sigma_{xy}(\hbar\omega)$. The optical conductivity $\sigma_{\alpha\beta}(\hbar\omega)$ was calculated with the Kubo–Greenwood formula:

$$\sigma_{\alpha\beta}(\hbar\omega) = \frac{ie^2\hbar}{N_k\Omega_c}\sum_k\sum_{n,m}\frac{f_{mk}-f_{nk}}{\varepsilon_{mk}-\varepsilon_{nk}}\frac{\langle\psi_{nk}|\upsilon_\alpha|\psi_{mk}\rangle\langle\psi_{mk}|\upsilon_\beta|\psi_{nk}\rangle}{\varepsilon_{mk}-\varepsilon_{nk}-(\hbar\omega+i\eta)} \tag{4}$$

where $\hbar$ is the reduced Planck constant, $\omega$ the angular frequency of the incident light, $e$ the elementary charge, $N_{\mathrm{k}}$ the total number of discretely sampled $k$-points in the first Brillouin zone, $\Omega_{\mathrm{c}}$ the unit-cell volume, $\psi_{\mathrm{nk}}$ and $\psi_{\mathrm{mk}}$ the Bloch eigenstates of bands $n$ and $m$ at wave vector $k$ with eigenenergies $\varepsilon_{\mathrm{nk}}$ and $\varepsilon_{\mathrm{mk}}$, $f_{\mathrm{nk}}$ and $f_{\mathrm{mk}}$ the Fermi–Dirac distribution functions, $v_\alpha$ and $v_\beta$ the components of the velocity operator, and $\eta$ the broadening parameter. To mimic the finite lifetime of the electrons, a Gaussian broadening of 0.1 eV was applied to the optical conductivity spectra. The real part of the diagonal elements and the imaginary part of the off-diagonal elements describe the absorption properties, whereas the imaginary part of the diagonal elements and the real part of the off-diagonal elements describe the dispersion properties. For a magnetic multilayer whose thickness $d$ is much smaller than the wavelength of the incident light, the complex polar Kerr angle, composed of the Kerr rotation angle $\theta_{\mathrm{K}}$ and the ellipticity $\varepsilon_{\mathrm{K}}$, can be expressed as:

$$\theta_K + i\varepsilon_K = i\frac{2\omega d}{c}\frac{\sigma_{xy}}{\sigma_{xx}^s} \tag{5}$$

where $c$ is the speed of light in vacuum, $\sigma_{xy}$ the off-diagonal complex component of the optical conductivity tensor, $\sigma_{xx}^S$ the diagonal optical conductivity of the non-magnetic substrate, which satisfies the corresponding relation $\sigma_{xx}^s = i(1-n^2)\omega/4\pi$, $n$ the substrate refractive index (taken as 1.46), and $d$ the thickness of the magnetic layer. Here the average thicknesses of the three Janus materials were adopted, namely 6.85 Å for $Cr_2SSeO$, 7.22 Å for $Cr_2STeO$ and 7.54 Å for $Cr_2SeTeO$. From the formula, the Kerr rotation angle $\theta_K$ is opposite in sign and proportional in magnitude to the real part $\mathrm{Re}(\sigma_{xy})$ of the off-diagonal optical conductivity; the real part of the off-diagonal component directly governs the value of the magneto-optical Kerr angle. The magnetic space group of the three Janus monolayers is P4′m′m; the combined symmetry of the diagonal mirror $\sigma_d$ and $mT$[46] ($m$ being an axial mirror along the $x$ or $y$ axis) forces $\sigma_{xy} \equiv 0$, leaving only the diagonal components non-zero, so that three Janus systems exhibits no MOKE. After uniaxial strain is applied, the structure is lowered from tetragonal P4mm to orthorhombic *Pmm2*, the symmetry of the diagonal mirror $\sigma_d$ is broken, and the magnetic space group becomes *Pm′m′2*; the off-diagonal component becomes an allowed component ($\sigma_{xy} \neq 0$), so that MOKE may arise, as shown in Fig. 4(a). To verify the above symmetry analysis and to examine the strain tunability of this response, we calculated the polar magneto-optical Kerr rotation spectra of the three Janus $Cr_2XYO$ monolayers under different uniaxial strains, as shown in Fig. 4(b)–(d). We find that the Kerr angle spectra under tensile and compressive strain are approximately mirror images of each other in sign: for example, the Kerr angle of $Cr_2SSeO$ in the near-infrared region is positive under tensile strain and negative under compressive strain, whereas the opposite holds in the near-ultraviolet region. Since, for a fixed magnetization direction, the sign of the Kerr angle mainly reflects the rotation direction of the reflected polarization and is easily affected by numerical details, we take the magnitude of the Kerr angle as the physical quantity measuring the response strength. To avoid the influence of numerical noise, the results at ±1% strain are not discussed. Overall, uniaxial strain can effectively enhance the MOKE response of the three Janus $Cr_2XYO$ monolayers, and its maximum magnitude increases with increasing strain amplitude. Taking $Cr_2SeTeO$ as an example, the maximum Kerr angle magnitudes under ±2%, ±3% and ±4% tensile/compressive strain are 44.8/44.3, 52.8/59.3 and 53.8/63.6 mdeg, respectively; $Cr_2STeO$ and $Cr_2SSeO$ reach 48.8/63.0 and 44.9/63.6 mdeg under ±4% tensile/compressive strain, respectively, all showing a trend of increase with strain. Compared with experiment, the polar Kerr angle of the established altermagnet MnTe[50] is only about 1.5 mdeg, and those reported for the noncollinear antiferromagnets Mn3X remain of the same small order[51,52], all far below the present values; theoretically, the peak value of the altermagnet $Cr_2O_2$ monolayer is about 100 mdeg[53], which is of the same order of magnitude as the present results.

In addition, the photon energies corresponding to the maximum Kerr angles of $Cr_2SeTeO$ and $Cr_2STeO$ always lie in the near-ultraviolet region and shift only slightly with strain (3.12~3.28 eV) as shown in Fig. S7 and S8, whereas the position of the maximum of $Cr_2SSeO$ is more sensitive to strain as shown in Fig. S6: in the small-strain range (≤ 2%) it lies in the violet/near-ultraviolet region (2.63~2.80 eV), while in the larger-strain range (−3% and ±4%) it moves to the near-infrared region (1.53~1.60 eV). This difference can be attributed to spectral-peak competition: each Kerr spectrum contains one characteristic peak in the near-infrared region and another in the violet/near-ultraviolet region, their relative intensities trade off with strain, and the maximum of the whole spectrum is given by the stronger one. For $Cr_2SeTeO$ and $Cr_2STeO$ the high-energy feature dominates at all strain amplitudes, so that the position of the maximum is relatively stable. In summary, uniaxial strain can significantly enhance the magnitude of the MOKE response of the Janus $Cr_2XYO$ monolayers, realizing the piezomagneto-optical effect.

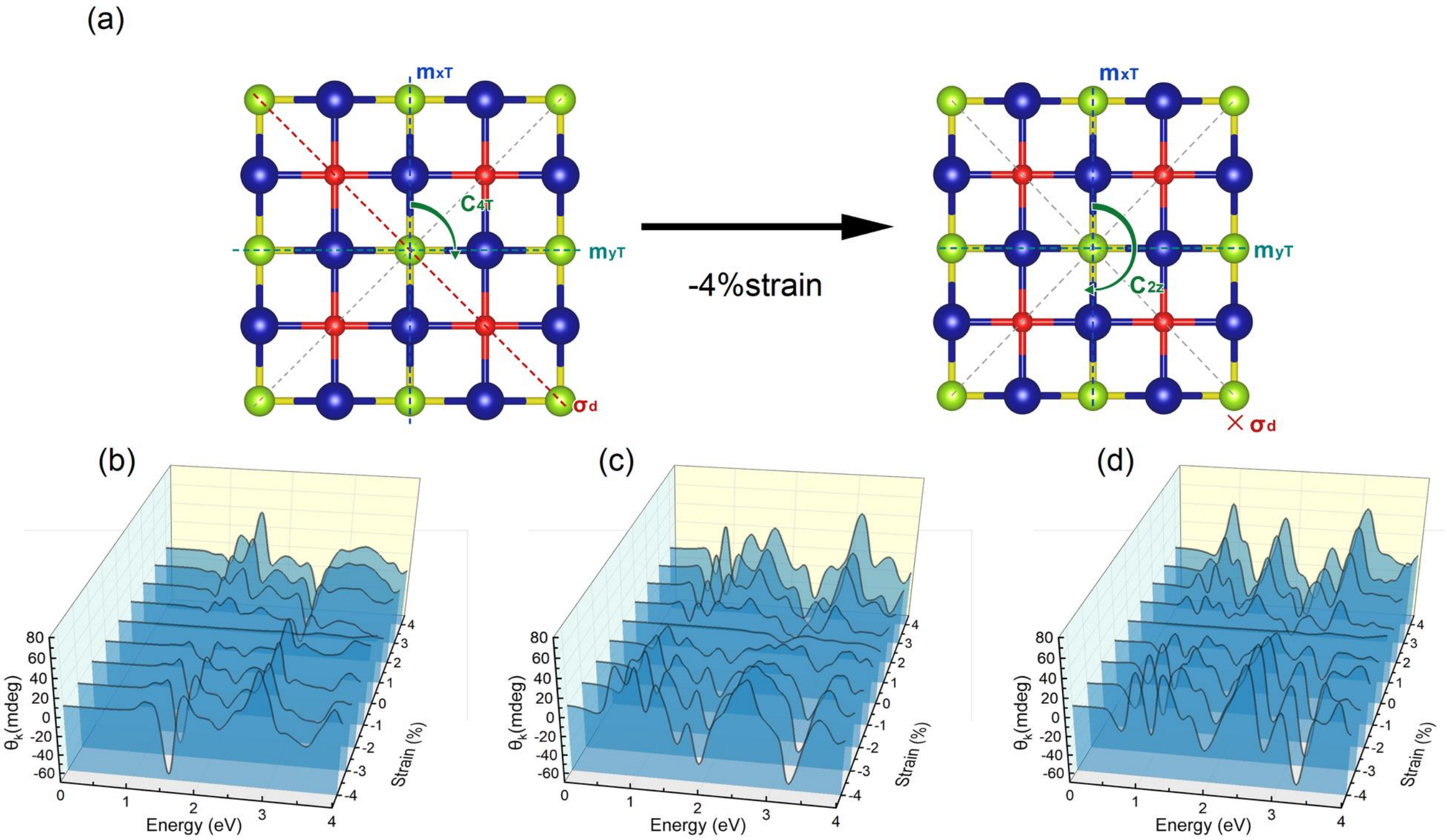

**FIG. 4.** Symmetry evolution and strain-dependent polar magneto-optical Kerr rotation angles of the three Janus $Cr_2XYO$ monolayers. (a) Comparison of the symmetry of $Cr_2SSeO$ without strain (left) and under −4% uniaxial strain (right), where the magnetic point group is lowered from $P4'm'm$ to $Pm'm'2$; (b)–(d) polar Kerr rotation spectra of $Cr_2SSeO$, $Cr_2STeO$ and $Cr_2SeTeO$ under different uniaxial strains.

## 3.6 Anomalous Hall Effect

To quantify charge transport in the Janus systems, we examined the AHE and calculated the anomalous Hall conductivity (AHC) $\sigma_{xy}$ within the Kubo linear-response framework combined with the Berry-phase formalism[14,15] by integrating the Berry curvature over the two-dimensional Brillouin zone:

$$\sigma_{xy} = \frac{e^2}{h} \sum_n \int_{BZ} \frac{f_n(k)\Omega_{n,z}(k)}{(2\pi)^2} dk \tag{6}$$

where $e$ is the elementary charge, $h$ the Planck constant, $f_n(k)$ the Fermi–Dirac distribution, and $\Omega_{n,z}(k)$ the $z$ component of the Berry curvature of band $n$ at $k$. The Berry curvature follows from the momentum-space distribution of the Bloch states:

$$\Omega_{n,z}(k) = 2\,\mathrm{Im} \sum_{m \neq n} \frac{\langle u_{nk} | v_x | u_{mk} \rangle \langle u_{mk} | v_y | u_{nk} \rangle}{(E_{mk} - E_{nk})^2} \tag{7}$$

In the above expression, $v$ is the velocity operator, $u_{nk}$ and $u_{mk}$ are the cell-periodic parts of the Bloch functions, and $E_{nk}$ and $E_{mk}$ are the eigenenergies of bands $n$ and $m$, respectively. We calculated the $\sigma_{xy}$ of the three Janus systems, as shown in Fig. 5(d–f), Fig. S9(d–f) and Fig. S10(d–f). It can be seen that for all three systems without strain $\sigma_{xy}$ is zero within the energy window from −1.5 to 1.5 eV; under uniaxial strain $\sigma_{xy}$ becomes non-zero, i.e. uniaxial strain produces an obvious AHE, namely the piezo-Hall phenomenon. Moreover, the response signal are pretty strong and the $|\sigma_{xy}|$ of $Cr_2STeO$ can reach up to 302 S $cm^{-1}$ under –4% uniaxial strain. Our results are higher than the previously predicted AHC of $RuO_2$[17,54] (~160 S $cm^{-1}$). From formula (6) it is known that the AHC is related to the integral of the occupied-state Berry curvature over the first Brillouin zone. To analyse the mechanism of the piezo-Hall phenomenon, we analysed the Berry curvature distributions of the unstrained and uniaxially strained systems, as shown in Fig. 5(a–c), Fig. S9(a–c) and Fig. S10(a–c). Without strain (magnetic space group $P4'm'm$), the diagonal mirror $\sigma_d$ ($C_{4z}T$ gives the same constraint) makes the Berry curvature of all occupied states at any $k$ point in the Brillouin zone equal in magnitude and opposite in sign to that at its mirror image $k'$, so that the contributions cancel point by point and the integral is strictly zero. Uniaxial strain lowers the magnetic space group to $Pm'm'2$, so that $\sigma_d$ and $C_{4z}T$ disappear simultaneously. When the Fermi level is shifted into the conduction or valence band, the integral of the Berry curvature over the first Brillouin zone can hardly remain zero, $\sigma_{xy}$ is no longer zero, and the piezo-Hall phenomenon occurs.

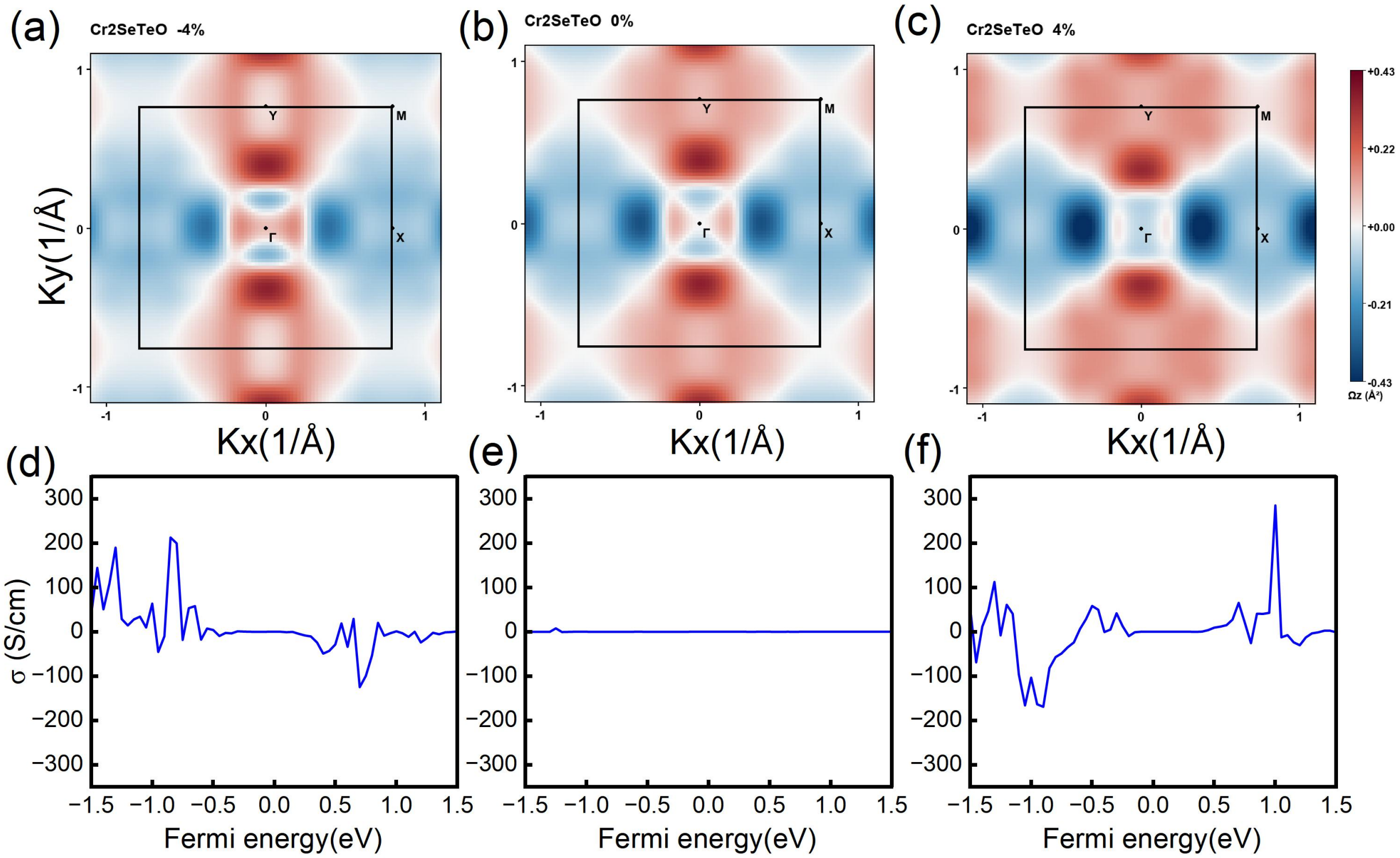

**FIG. 5.** Berry curvature distribution evolution and anomalous Hall effect of the Janus $Cr_2SeTeO$ monolayer. (a)–(c) Berry curvature distribution in the first Brillouin zone at −4%, 0 and +4% uniaxial strain, red and blue denoting positive and negative contributions. (d)–(f) Anomalous Hall conductivity of the $Cr_2SeTeO$ monolayer as a function of Fermi level at −4%, 0, and +4% strain.

## 4. Conclusions

First-principles calculations predict that Janus $Cr_2XYO$ (X/Y = S, Se, Te) monolayers are thermally, dynamically, and mechanically stable and host a multipiezo effect comprising five coexisting responses: piezovalley, piezomagnetism, piezoelectricity, piezomagneto-optics, and piezo-Hall. Janus formation breaks the out-of-plane mirror and spatial-inversion symmetries while retaining the in-plane fourfold symmetry, giving rise to an intrinsic out-of-plane polarization and preserving the altermagnetic spin splitting. Uniaxial strain further removes the $\sigma_d$ and $C_4zT$ symmetries, lifting the degeneracy of the X/Y valleys and activating piezomagneto-optics and piezo-Hall channels that are strictly forbidden by symmetry, with Kerr rotation angles of 44.9~63.6 mdeg and an AHC of 151~302 S $cm^{-1}$. The piezomagnetic efficiency under carrier doping is found to be governed by the spin splitting at the valleys rather than by the valley splitting alone: in spin-valley-locked systems whose valley splitting occurs at high-symmetry points, the spin polarization is almost complete under very small strain, whereas $Cr_2SSeO$, which exhibits line-type valley splitting of only about 2 meV along lines between high-symmetry points, responds weakly and appreciably only under −4% compressive strain. This criterion is expected to facilitate the screening of high-efficiency piezomagnetic systems. The intrinsic out-of-plane polarization yields a piezoelectric strain coefficient $d_{31}$ of 0.81 pm/V for $Cr_2STeO$, while $Cr_2SeTeO$ exhibits a magnetocrystalline anisotropy energy of 1.51 meV/f.u., which stabilizes its magnetic state at finite temperature. Because the five responses originate from the same symmetry breaking, they can be manipulated along a single strain path. These results establish a strain-programmable multipiezo effect in two-dimensional altermagnets and identify a material platform for multifunctional nanoelectronic devices.

## CRediT authorship contribution statement

**Kai Cheng**: Conceptualization, Funding acquisition, Investigation, Project administration, Supervision, Writing – original draft, Writing – review and editing. **Liuzhen He**: Data curation, Software, Visualization, Investigation, Writing – original draft, Writing – review and editing. **Sandong Guo**: Supervision, Conceptualization, Writing – review and editing. **Yan Su**: Investigation, Writing – review and editing. **Xue Jiang**: Conceptualization, Software, Writing – review and editing. **Jijun Zhao**: Conceptualization, Investigation, Writing – review and editing. All authors have read and approved the final version of the manuscript.

## Funding

This work was supported by Natural Science Basic Research Program of Shaanxi Province (2025JC-YBMS-045), the National Natural Science Foundation of China (12004303), and the University-level Innovation and Entrepreneurship Training Program for College Students (S202611664106).

## Conflict of interest

The authors declare that they have no known competing financial interests or personal relationships that could appear to influence the work reported in this paper.

## Data availability statement

The data that support the findings of this study are available from the corresponding author upon reasonable request.

## Supplementary material

Spin-resolved band structures of the parent $Cr_2X_2O$ monolayers; Three AFM configurations and total energy comparison of the different magnetic configurations of Janus $Cr_2XYO$ monolayers; Band structure comparison between the DFT-calculated and Wannier-interpolated results; Structural stability and electrostatic potential distribution of the $Cr_2STeO$ and $Cr_2SeTeO$ monolayers; Net magnetization evolution with strain of the $Cr_2SSeO$ and $Cr_2STeO$ monolayers; the magneto-optical Kerr rotation angle spectra of the three monolayers under strains; and the Berry curvature distributions and AHC of the $Cr_2SSeO$ and $Cr_2STeO$ monolayers at −4%, 0 and +4% strain.

# ***Supporting Information for***

# Symmetry-driven Multipiezo Effect with Five Coexisting Responses in Janus $Cr_2XYO$ Altermagnets

Kai Cheng,[1] Liuzhen He,[1] Sandong Guo,[1,*] Yan Su,[2] Xue Jiang,[3,4] and Jijun Zhao[3,4,*]

*[1]School of Electronic Engineering, Xi’an University of Posts and Telecommunications, Xi’an 710121, China*

*[2]Key Laboratory of Materials Modification by Laser, Ion and Electron Beams (Dalian University of Technology), Ministry of Education, Dalian 116024, China*

*[3]Guangdong Basic Research Center of Excellence for Structure and Fundamental Interactions of Matter, Guangdong Provincial Key Laboratory of Quantum Engineering and Quantum Materials, School of Physics, South China Normal University, Guangzhou 510006, China*

*[4]Quantum Science Center of Guangdong-Hong Kong-Macao Greater Bay Area, Shenzhen-Hong Kong International Science and Technology Park, Shenzhen 518000, China*

*****Correspondence and requests for materials should be addressed to Sandong Guo (sandongyuwang@163.com)or Jijun Zhao (zhaojj@scnu.edu.cn)

**Table S1** Total energies (eV) of the different magnetic configurations of the $2\times2\times1$ supercells of the three Janus $Cr_2XYO$ monolayers.

| | FM | Néel AFM | stripe AFM | zigzag AFM |
|---|---|---|---|---|
| $Cr_2SSeO$ | −126.622 | −127.486 | −127.090 | −127.084 |
| $Cr_2STeO$ | −123.457 | −123.947 | −123.699 | −123.679 |
| $Cr_2SeTeO$ | −120.439 | −121.099 | −120.796 | −120.769 |

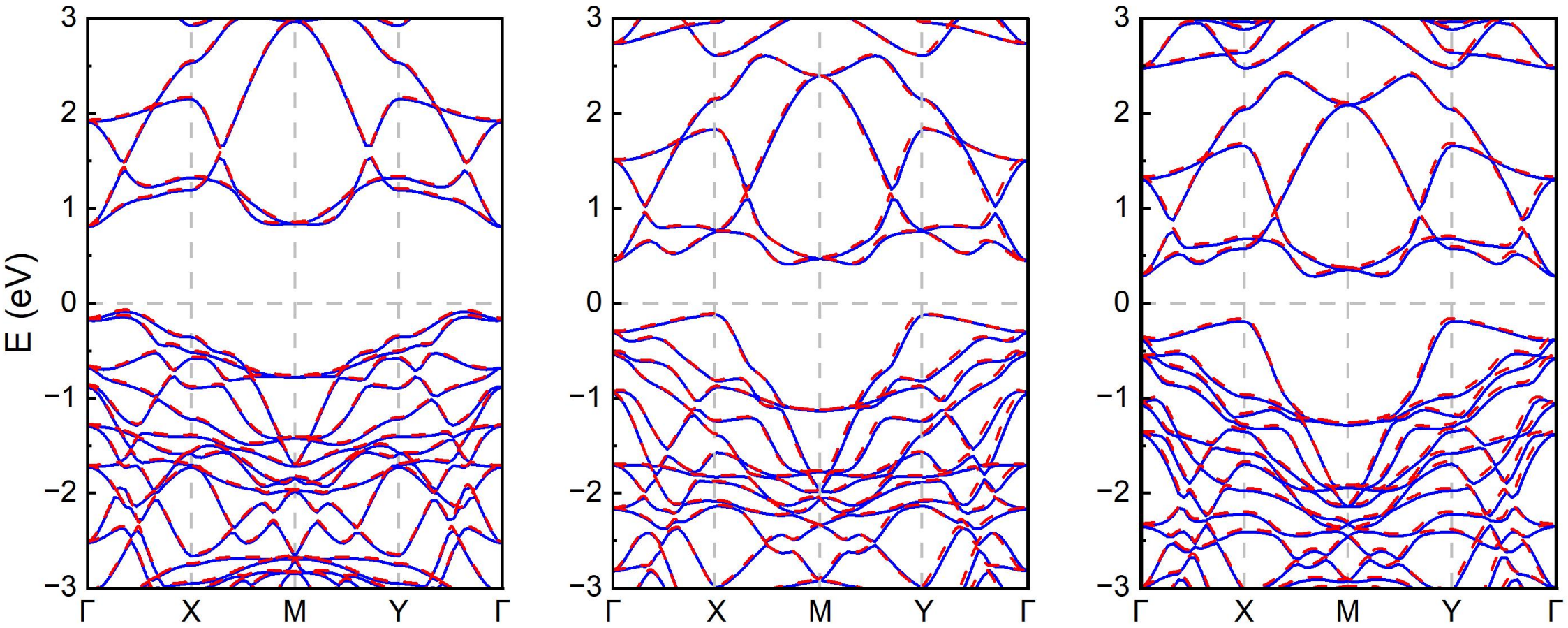

**Fig. S1** Band structures comparison between the first-principles results (blue solid lines) and the Wannier-interpolated results (red dashed lines) of (a) $Cr_2SSeO$, (b) $Cr_2STeO$, and (c) $Cr_2SeTeO$.

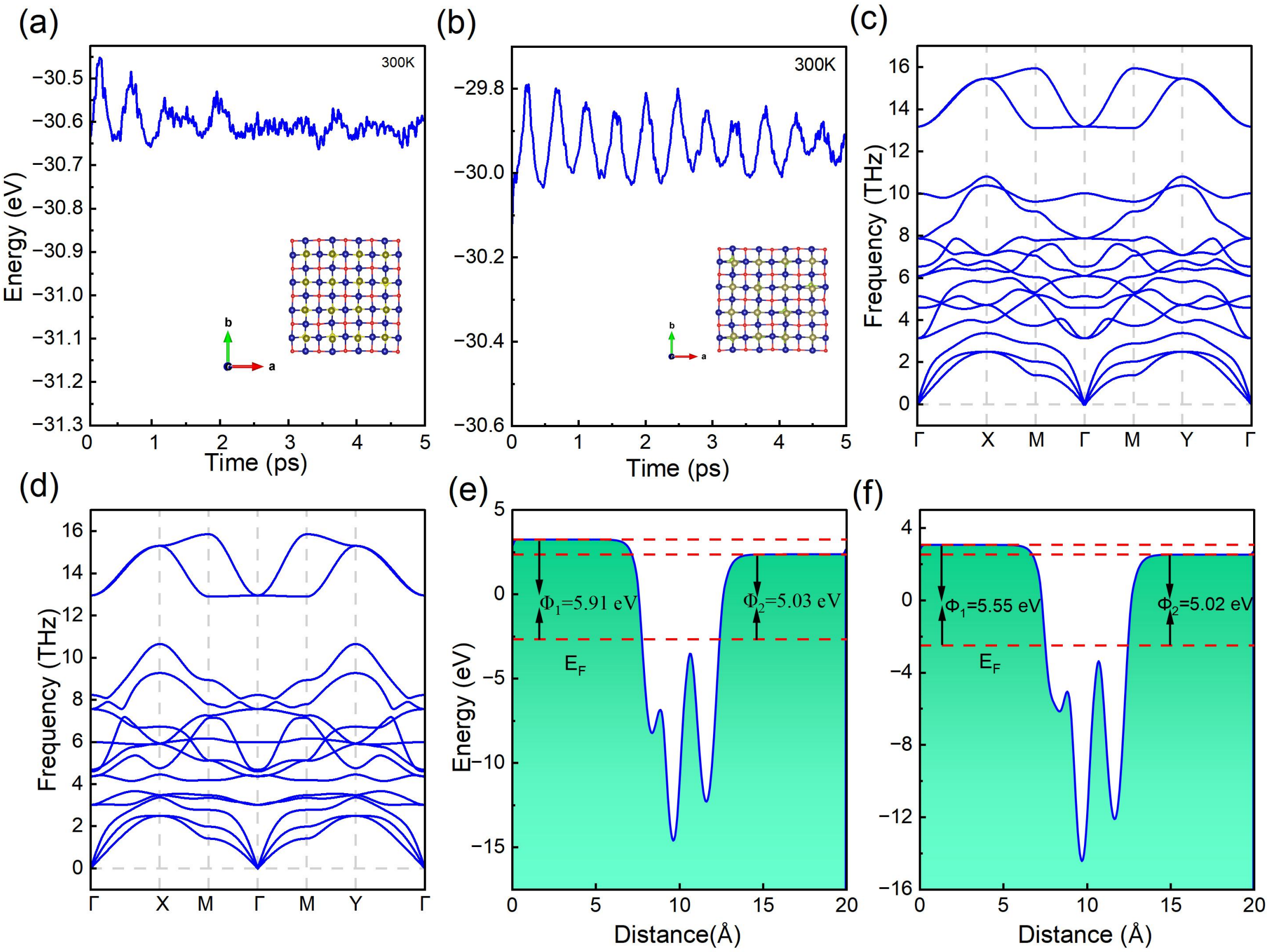

**Fig. S2** Verification of the structural stability and electrostatic potential distribution of the $Cr_2STeO$ and $Cr_2SeTeO$ monolayers. The total energy of (a) Cr2STeO and (b) $Cr_2SeTeO$ monolayers during AIMD at 300 K, the inset showing the final atomic configuration. Phonon dispersion spectra of the (c) $Cr_2STeO$ and (d) $Cr_2SeTeO$ monolayers along the high-symmetry paths of the Brillouin zone; Planar-averaged electrostatic potential of the (e) $Cr_2STeO$ and (f) $Cr_2SeTeO$ monolayers along the out-of-plane direction, the dashed lines marking the Fermi level and the vacuum levels on both sides.

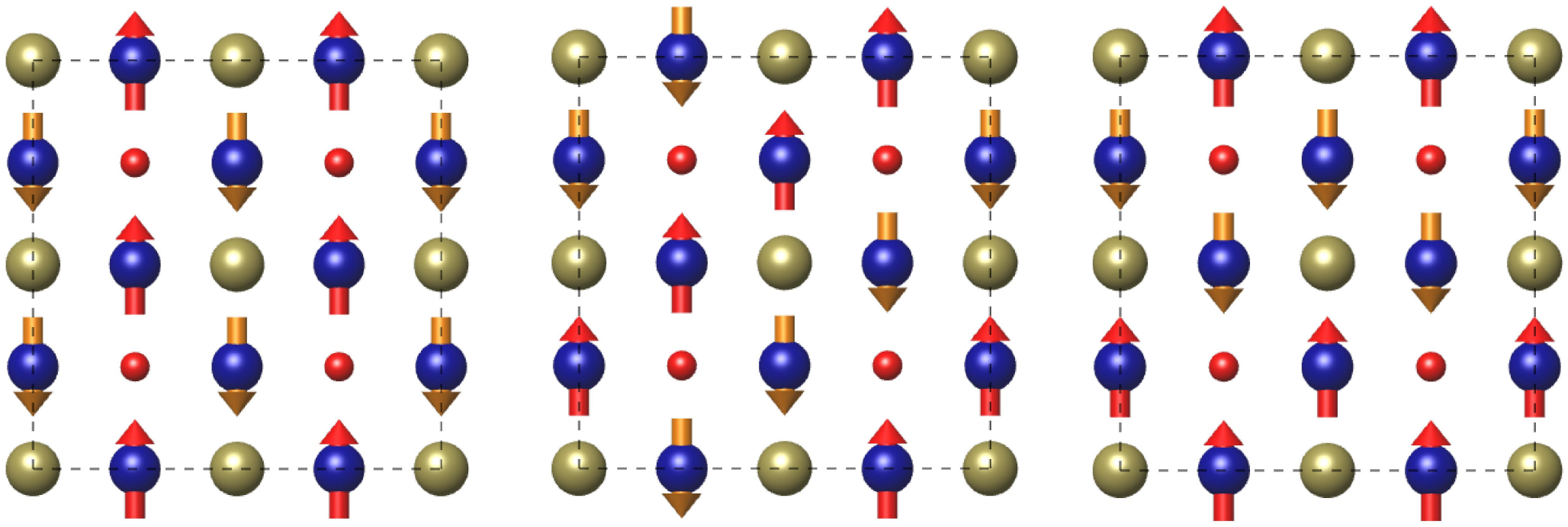

**Fig. S3** Three AFM magnetic configurations of $Cr_2XYO$ from left to right: Néel AFM, stripy AFM and zigzag AFM.

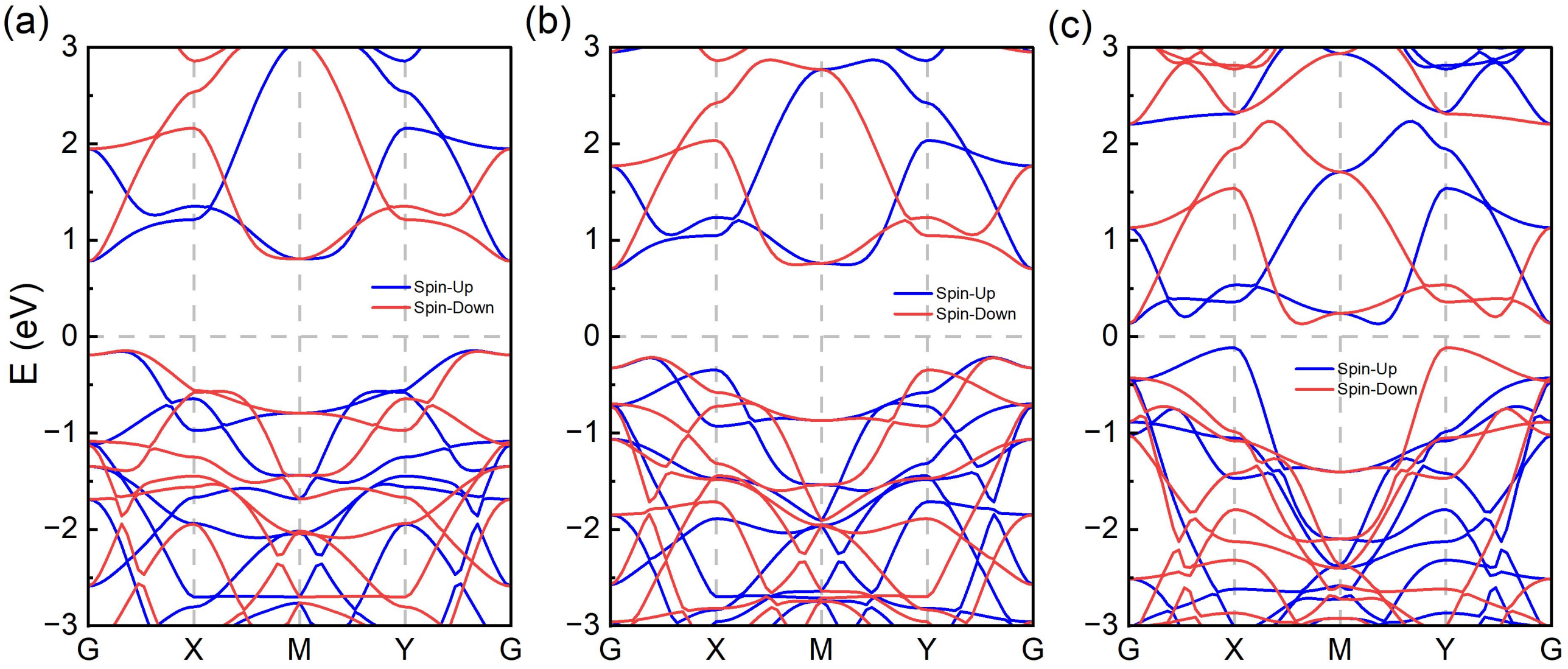

**Fig. S4** Spin-resolved electronic band structures of the $Cr_2X_2O$ monolayers: (a) $Cr_2S_2O$, (b) $Cr_2Se_2O$, and (c) $Cr_2Te_2O$. Blue and red curves represent spin-up and spin-down states, respectively.

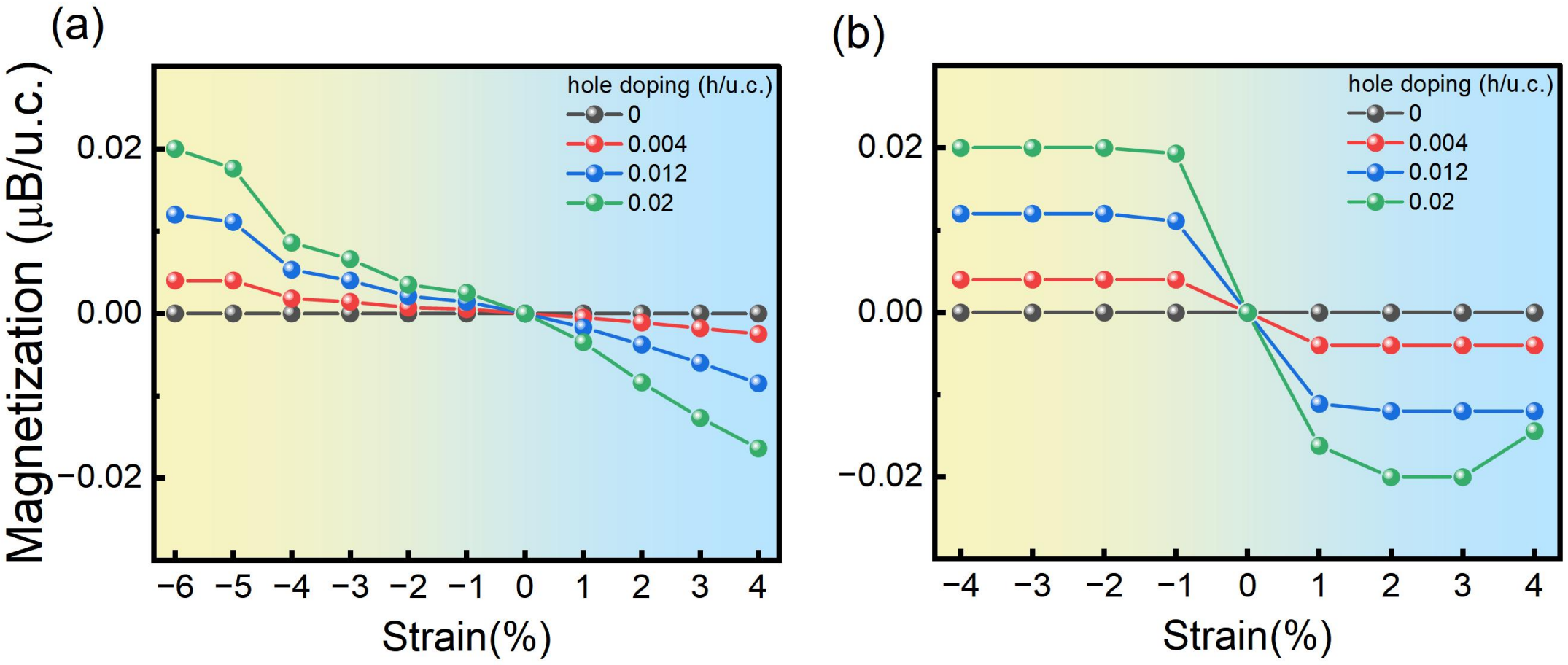

**Fig. S5** Evolution of the net magnetization of (a) $Cr_2SSeO$ and (b) $Cr_2STeO$ with uniaxial strain at different hole-doping concentrations

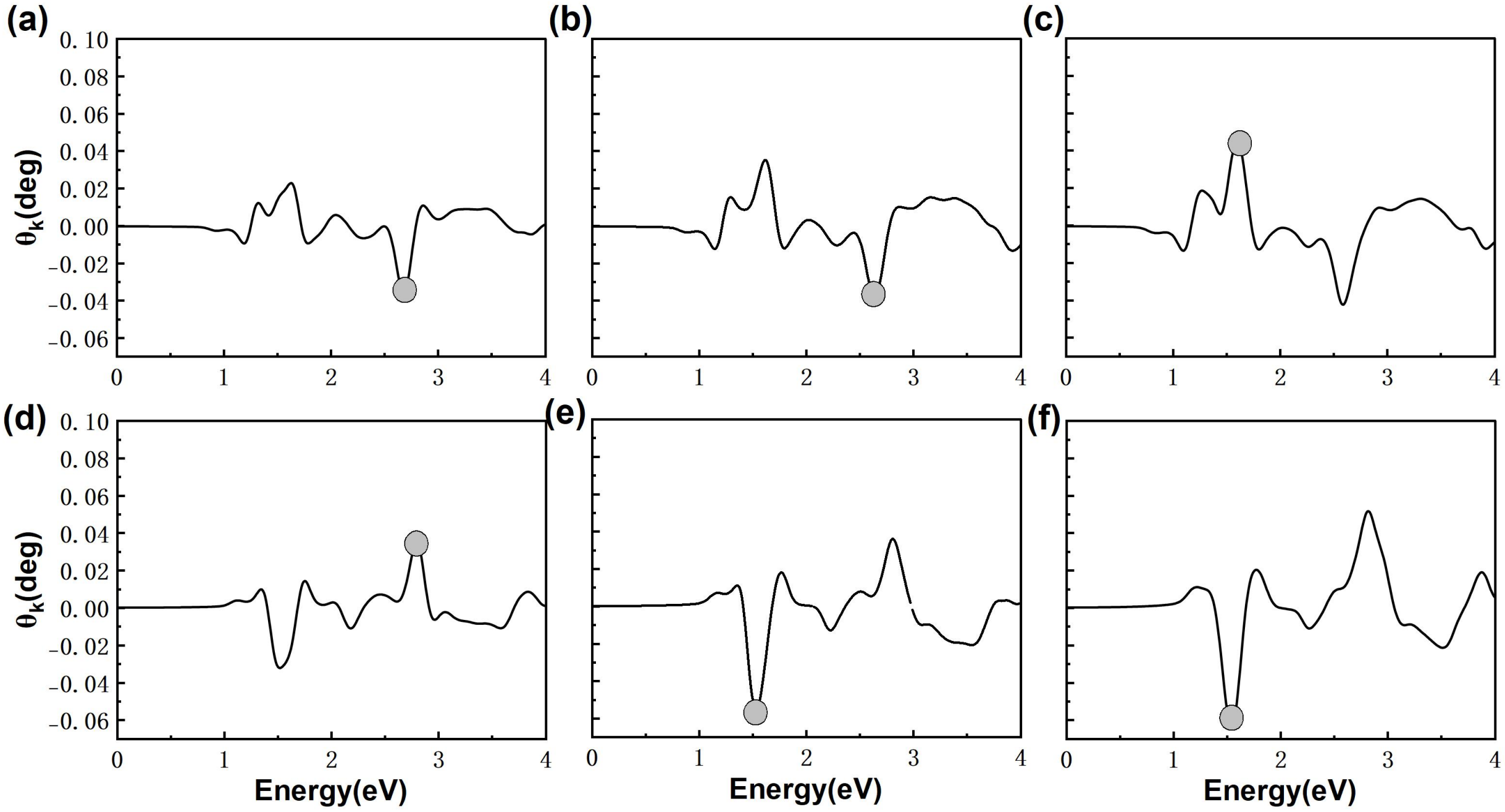

**Fig. S6** Magneto-optical Kerr rotation angle spectra of the $Cr_2SSeO$ monolayer under uniaxial strain. (a) +2% tensile strain; (b) +3% tensile strain; (c) +4% tensile strain; (d) −2% compressive strain; (e) −3% compressive strain; (f) −4% compressive strain. Grey markers indicate the maximum magnitude of the Kerr angle.

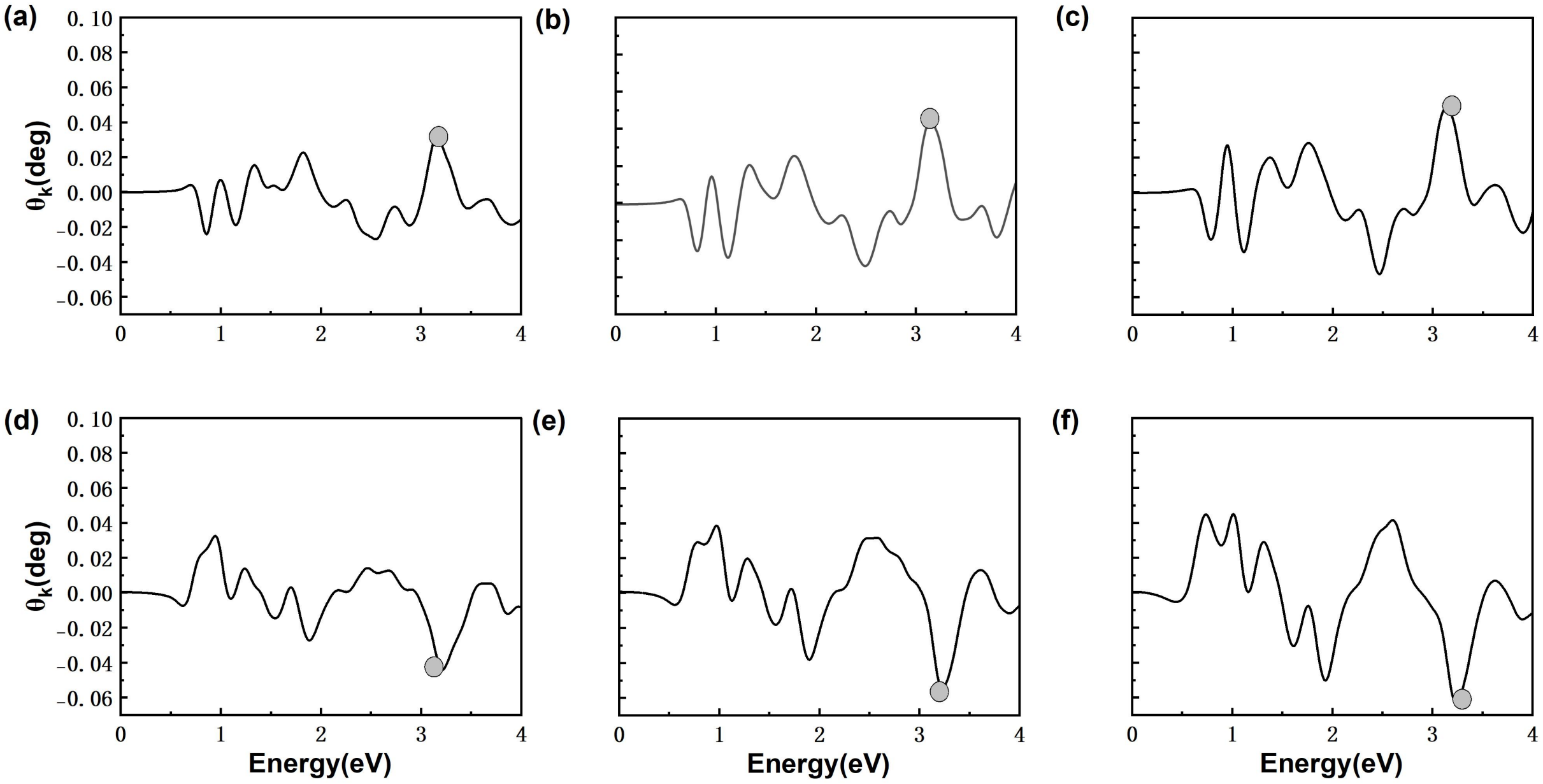

**Fig. S7** Magneto-optical Kerr rotation angle spectra of the $Cr_2STeO$ monolayer under uniaxial strain. (a) +2% tensile strain; (b) +3% tensile strain; (c) +4% tensile strain; (d) −2% compressive strain; (e) −3% compressive strain; (f) −4% compressive strain. Grey markers indicate the maximum magnitude of the Kerr angle.

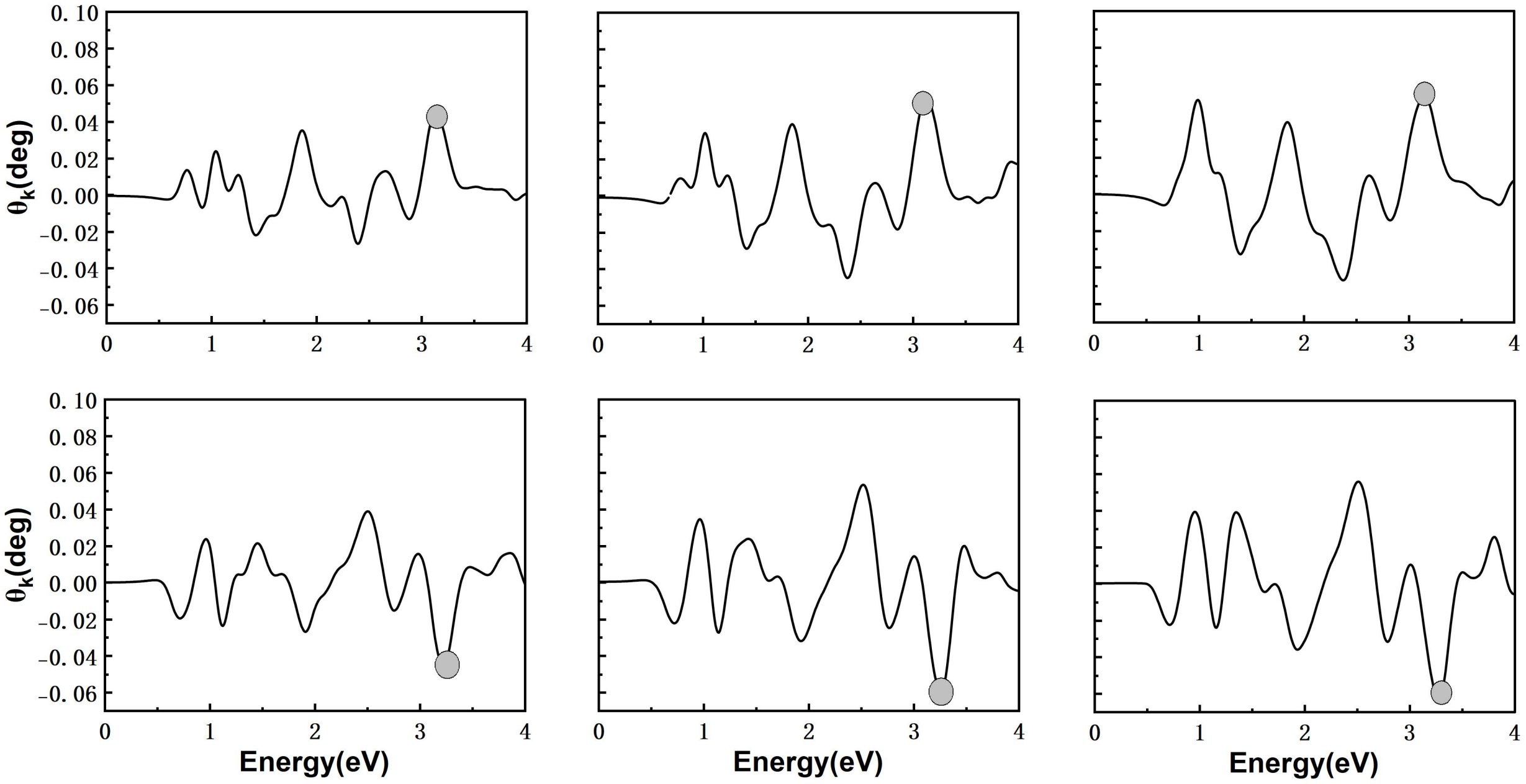

**Fig. S8** Magneto-optical Kerr rotation angle spectra of the $Cr_2SeTeO$ monolayer under uniaxial strain. (a) +2% tensile strain; (b) +3% tensile strain; (c) +4% tensile strain; (d) −2% compressive strain; (e) −3% compressive strain; (f) −4% compressive strain. Grey markers indicate the maximum magnitude of the Kerr angle.

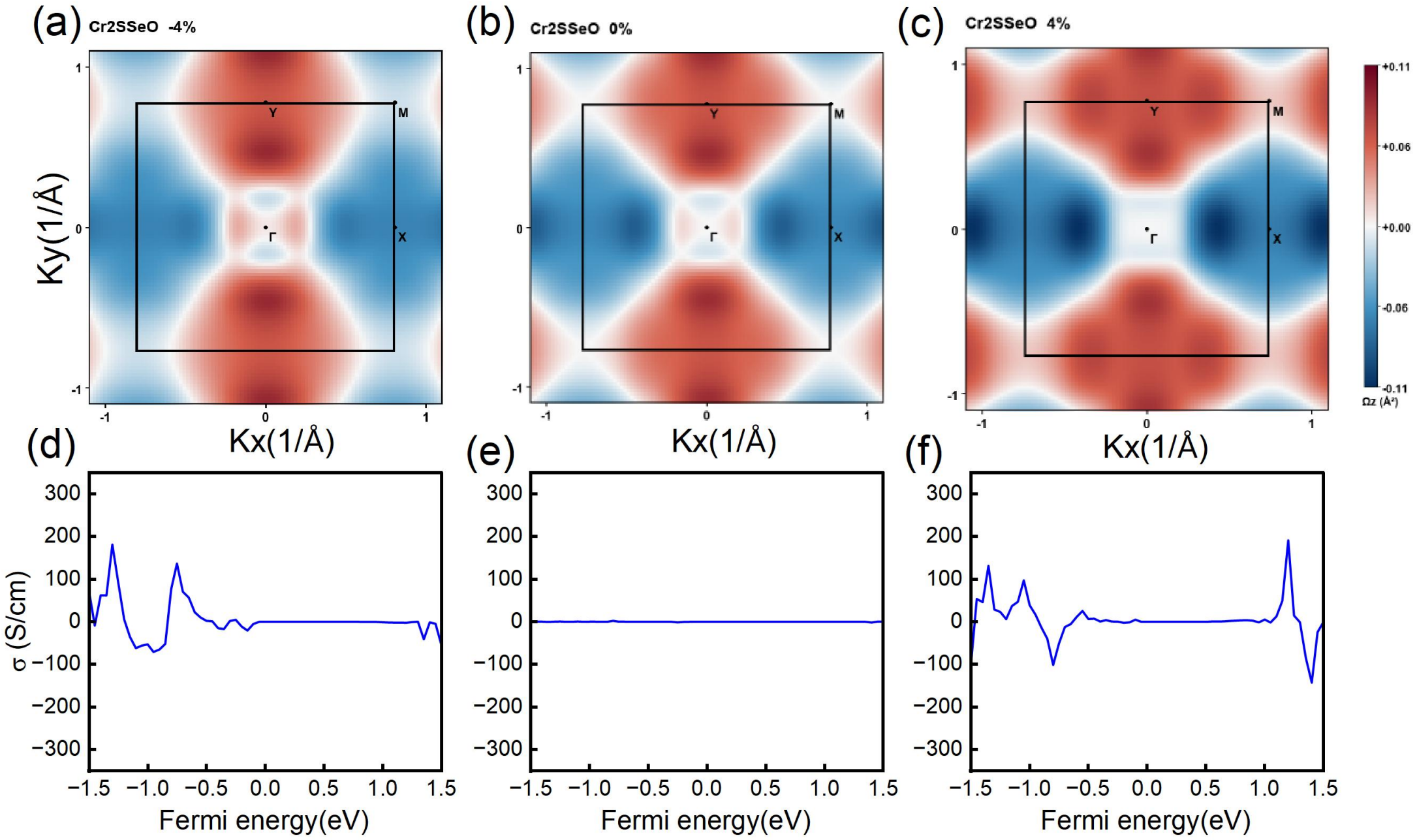

**FIG. S9.** Berry curvature distribution evolution and anomalous Hall effect of the Janus $Cr_2SSeO$ monolayer. (a)–(c) Berry curvature distribution in the first Brillouin zone at −4%, 0 and +4% uniaxial strain, red and blue denoting positive and negative contributions. (d)–(f) Anomalous Hall conductivity of the $Cr_2SeTeO$ monolayer as a function of Fermi level at −4%, 0, and +4% strain.

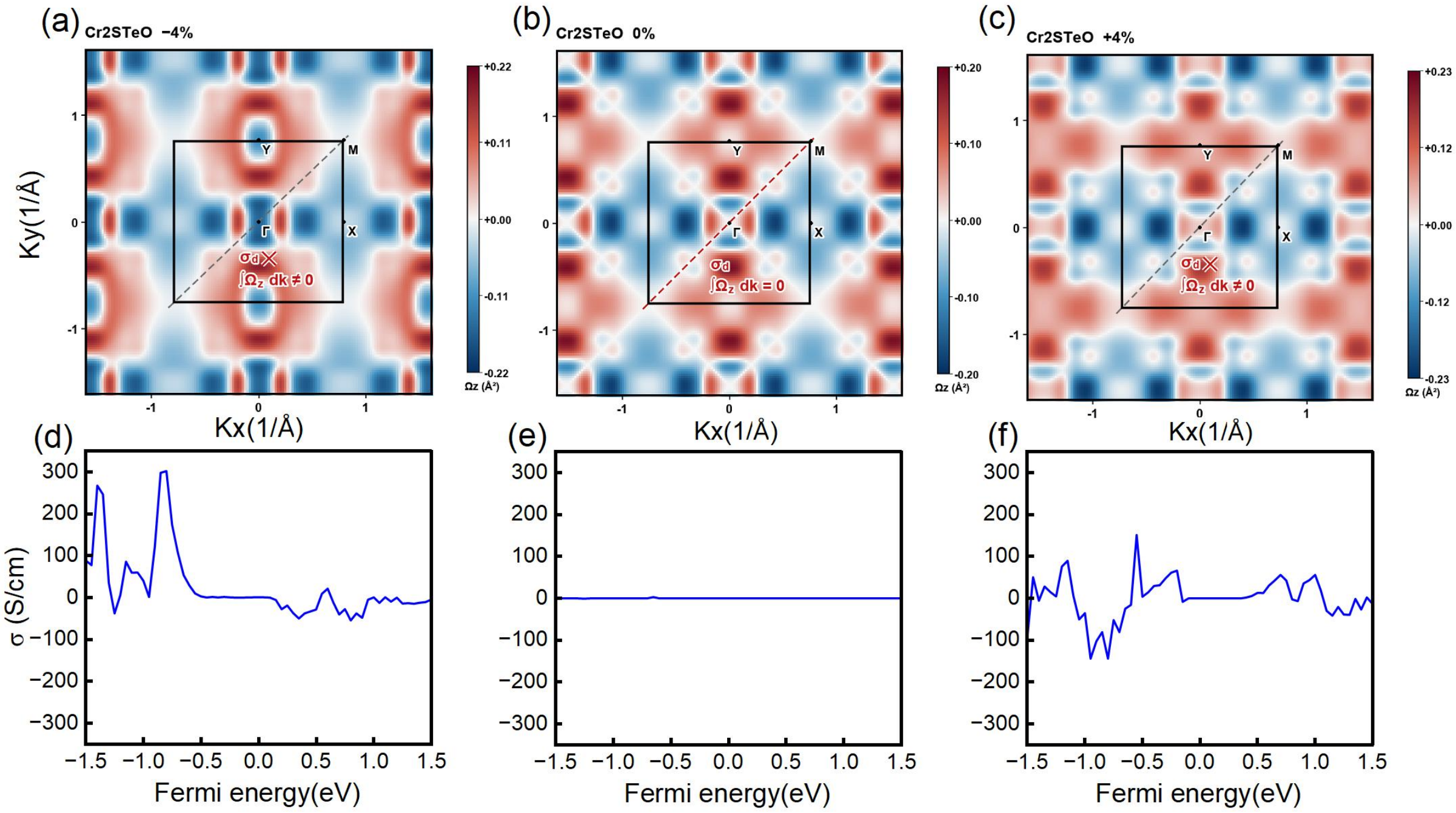

**Fig. S10** Berry curvature distribution evolution and anomalous Hall effect of the Janus $Cr_2STeO$ monolayer. (a)–(c) Berry curvature distribution in the first Brillouin zone at −4%, 0 and +4% uniaxial strain, red and blue denoting positive and negative contributions. (d)–(f) Anomalous Hall conductivity of the $Cr_2SeTeO$ monolayer as a function of Fermi level at −4%, 0, and +4% strain.